\documentclass[twocolumn]{aastex701}

\newcommand{\code}[1]{\texttt{\detokenize{#1}}}
\newcommand{\Pexo}{$P_{\rm exo}$}
\shorttitle{\emph{Gaia} DR4: Giant Planet Mass Dependence on Stellar Mass}
\shortauthors{Chachan, Blunt, \& Fortney}

\begin{document}

\title{\emph{Gaia} DR4 Hints at Giant Planet Mass Dependence on Stellar Mass}

\author[0000-0003-1728-8269]{Yayaati Chachan}
\affiliation{Department of Astronomy and Astrophysics, University of California, Santa Cruz, CA 95064, USA}
\email[show]{ychachan@ucsc.edu}

\author[0000-0002-3199-2888]{Sarah Blunt}
\affiliation{University of Colorado Boulder, Boulder, CO, USA}
\email{sarah.blunt.3@gmail.com} 

\author[0000-0002-9843-4354]{Jonathan J. Fortney}
\affiliation{Department of Astronomy and Astrophysics, University of California, Santa Cruz, CA 95064, USA}
\email{jfortney@ucsc.edu}

\begin{abstract}
\emph{Gaia} DR4 will have a profound influence on our knowledge of giant planet occurrence rate at $\sim 1$--$3$ au. DR4's planet yield of $\sim 2{,}000$ high probability candidates with median masses $<13~{\rm M_{Jup}}$ is significantly lower than initially anticipated by the community. Here, we show that the observed planet yield and population properties are in good agreement with the predictions of \cite{Chachan2026a}. This agreement is a result of two features of the occurrence rate that were captured quantitatively by this theoretical study: a fall-off in giant planet occurrence at $\sim 5-7~{\rm M_{Jup}}$ around solar mass stars (in agreement with \citealt{Segransan2026}) and a strong stellar mass dependence ($\propto M_\star^1$--$M_\star^{3/2}$) of the planet mass at which this fall-off happens. We use the \emph{Gaia} catalog of high probability exoplanet candidates to show that planet detections indeed fall off at a stellar-mass dependent planet mass threshold. However, our preliminary estimate of this dependence ($\propto M_\star^2$) is steeper than our predictions. Moreover, a notable difference from our predictions is the near absence of astrometric giant planets around M stars ($<0.6~{\rm M}_\odot$). This is either due to the exoplanet selection criterion employed by the \emph{Gaia} catalog or potentially due to the steep $M_\star$ dependence we find for the planet mass at which occurrence rate declines. Finally, we do not find any evidence to suggest that the location at which giant planet occurrence rate peaks depends on stellar mass.

\end{abstract}

\section{Introduction} 

The \emph{Gaia} mission's fourth data release (DR4) will revolutionize our knowledge of the giant planet population at a few au \citep{Prusti2016, Brown2026, Segransan2026, Sozzetti2026}. By monitoring and precisely measuring the position of a billion stars, it has revealed the tell-tale astrometric signature of orbital motion of stars caused by the presence of giant planets around them.
\emph{Gaia} is particularly impactful for giant planets because it probes this population at distances ($1-10$ au) where they appear to be most common \citep{Fernandes2019, Wittenmyer2019, Fulton2021}. It also provides a volume-limited sample that suffers from little selection bias relative to long-term radial velocity monitoring and provides an estimate of the true companion masses. The initial exoplanet catalog put forward by \cite{Sozzetti2026} contains $\sim 3{,}600$ objects with masses $< 13$ M$_{\rm Jup}$ and $\sim 2{,}300$ of these have a high likelihood of being bona fide planets. This treasure trove of giant planets will solidify prior population-level inferences made via radial velocity \citep{Cumming2008, Mayor2011, Wittenmyer2019, Fulton2021} and microlensing \citep{Gould2010, Suzuki2016, Clanton2016} and reveal new features in the population's properties that were hitherto inaccessible.

\emph{Gaia} is sensitive to massive giant planets $> 1~{\rm M_{Jup}}$ around a wide range of stellar types and therefore it is particularly valuable for studying how giant planet occurrence rate varies with stellar mass. By enabling the study of the most massive giant planets, it also holds the promise to reveal the processes that set the terminal masses of giant planets \citep[e.g.,][]{Tanigawa2016, Ginzburg2019, Rosenthal2020}. In \cite{Chachan2026a}, we used gas accretion prescriptions applicable to the runaway accretion regime from \cite{Choksi2023} to predict the planet mass at which we expect giant planet occurrence rate to decline and the dependence of this threshold mass on host star mass. We found that this threshold mass is $\sim 5-7~{\rm M_{Jup}}$ at 1 au around a solar mass star and it depends strongly on stellar mass $M_\star$, scaling as $\approx M_\star^1$ and $\approx M_\star^{3/2}$ in the passively and viscously heated regions of the disk, respectively. These predictions agree quantitatively with the pre-\emph{Gaia} RV surveys that hinted at a decline in occurrence rate in the $3-10~{\rm M_{Jup}}$ range \citep{Fulton2021} and at a planet mass dependence on stellar mass \citep{VanZandt2026}. More importantly, they dramatically lower the expected planet yield of \emph{Gaia} compared to previous estimates \citep{Perryman2014, Lammers2025} that did not account for a decline in the occurrence rate as a function of planet mass and its stellar mass dependence. \emph{Gaia} DR4 provides us with the opportunity to test these predictions and reveal the underlying giant planet mass distribution and its dependence on stellar mass. In this work, we provide a preliminary comparison of predictions from \cite{Chachan2026a} with the observed \emph{Gaia} population.

The paper is organized as follows. In Section~\ref{sec:Gaia_sample}, we detail the construction of our exoplanet sample from \emph{Gaia} DR4 based on \cite{Sozzetti2026}. We compare the observed \emph{Gaia} planet yield and properties to semi-analytical predictions from \cite{Lammers2025} and \cite{Chachan2026a} in Section~\ref{sec:appraisal}. In Section~\ref{sec:Mp_Mstar} we present evidence that supports the prediction of \cite{Chachan2026a} that the planet mass at which giant planet occurrence rate falls off depends on stellar mass. We conclude in Section~\ref{sec:conclusions} with a discussion of the implications of our work and associated caveats that motivate future work.

\section{Planet sample from \emph{Gaia}}
\label{sec:Gaia_sample}

We use the \code{gaia_exoplanet_candidates} catalog from \cite{Sozzetti2026} and retrieve properties of companions from the \emph{Gaia} archive. In the main exoplanet catalog, we find 8225 astrometric candidates (with assigned ASOIs) in the table, 161 of which are included solely on the basis of the criterion (probability of being a `dark' companion, i.e., one that does not contribute any flux, $P_{\rm dark} > 0.5$) specified in \cite{Segransan2026}\footnote{The total number of astrometric candidates and the number of candidates included solely on the basis of $P_{\rm dark}$ both differ by 5 from reported numbers in \citealt{Sozzetti2026}. The total number of candidates that meet $P_{\rm dark} > 0.5$ is also found to be discrepant, with 1016 such candidates in agreement with \cite{Segransan2026} but different from the 1053 candidates mentioned in \cite{Sozzetti2026}.}. We \code{LEFT JOIN} the candidate table with the mass (\code{nss_masses} and \code{nss_masses_supp}) and orbital (\code{nss_two_body_orbit} and \code{nss_multiple_orbits} as well as their supplementary tables with suffix \code{_supp}) tables and match on the \code{source_id}. \cite{Sozzetti2026} mention that the selection function for the mass of the candidates is complex and here we document our effort to reproduce it. 

For candidates that have a single solution in the \code{solution_type} column of the catalog, we adopt the stated solution from the relevant mass and orbit tables. For candidates with multiple solutions, we use the following order to determine which solution to use. Supplementary tables take precedence over the default table. \code{nss_multiple_orbits} solutions take precedence over \code{nss_two_body_orbit} solutions\footnote{It is worth noting that the \code{nss_multiple_orbits} table is only ever populated by the exoplanet pipeline of \cite{sahlmann2026gaiadatarelease4}, while the \code{nss_two_body_orbit} may be populated by the exoplanet pipeline or the astrometric binary star pipeline of \cite{Arenou2026}. These pipelines are similar, but make subtly different choices in data selection and posterior computation.}. For multiple orbital fits within the same table (typically involving \code{Orbital} solutions), we choose \code{Orbital} or \code{OrbitalPoorlyConstrained} over \code{OrbitalAlternative} as long as the astrometric jitter for the \code{OrbitalAlternative} solutions is not better than the fiducial solutions at the $3\,\sigma$ level. We leave out candidates which have a spectroscopic binary solution and an orbital solution to keep these potential false positive candidates from sneaking into our sample. We verify that none of these candidates would be a part of our sub-samples even if we retained these candidates.

\cite{Sozzetti2026} opt to decide whether an astrometric signal is due to an exoplanet candidate by comparing the positions of the stars on the HR diagram. Nearly equal mass binaries that can produce astrometric signals that are similar to those produced by exoplanet candidates are offset from the main sequence by virtue of being brighter than expected. This metric works best for FGK stars for which the main sequence and equal mass binary tracks are well-separated in the HR diagram and is not reliable for M stars, pre-main sequence stars, and giant stars. A lower limit on the companion mass is calculated assuming it does not contribute to the flux, i.e., the dark mass $M_{\rm dark}$
\begin{equation}
    (M_{\rm dark} + M_1) \left(\frac{M_{\rm dark}}{M_{\rm dark} + M_1}\right)^3 = \frac{(a_0 / \varpi)^3}{(P/365.25)^2},
    \label{eq:Mdark}
\end{equation}
where $M_1$ is the mass of the primary (the host star), the masses are in M$_\odot$, $a_0$ is the angular semi-major axis of the photocenter, $\varpi$ is the star's parallax, and $P$ is the orbital period in days. For a majority of our sources, we use the primary masses (and, implicitly, metallicity values) determined by the NSS pipeline, as described in \cite{Arenou2026}. Briefly, the masses of primary objects identified as SB1s by \emph{Gaia} spectroscopy were determined by spectral fitting, and masses of astrometric binaries were determined by isochrone fitting. Metallicity values were output from independent pipelines, and were assumed to be solar in the absence of outputs. For a small fraction of our sample included on the basis of $P_{\rm dark}$ from \cite{Segransan2026}, primary mass estimates are based on the empirical dwarf sequence of \cite{Mamajek2022}.

In the \code{nss_masses} main and supplementary tables, the 16th percentile estimate of $M_{\rm dark}$ is reported in \code{m2_lower}. For candidates that have both a lower and upper limit of 0 on the flux ratio relative to the primary (i.e., for candidates that are almost certainly dark), \code{m2} and \code{m2_upper} report the median and the 84th percentile estimate of the dark mass. We verify the given values of \code{m2} by comparing with our calculated $M_{\rm dark}$ values and find that all of them agree to within 1\%. \cite{Sozzetti2026} derive two probabilistic measures, \code{exoplanet_candidate_hrd_proba} (\Pexo) and \code{lowmass_candidate_hrd_proba} ($P_{\rm low}$), to determine whether an astrometric candidate is an exoplanet candidate or not by comparing \code{m2_lower} with mass limits of 20 M$_{\rm Jup}$ and 80 M$_{\rm Jup}$, respectively. Our main analysis uses only those candidates for which \Pexo = 1. This corresponds to 922 candidates below 30 M$_{\rm Jup}$ and 893 candidates below 13 M$_{\rm Jup}$ using \code{m2_lower} for the mass cutoff. For \Pexo = 1 candidates, both the lower and the upper limits on the flux ratio of the candidate and the host star are 0 so \code{m2_lower}, \code{m2}, and \code{m2_upper} values are available (with the exception of one candidate for which we calculate $M_{\rm dark}$ ourselves). In our analysis, we use the median \code{m2} values, which differs from the choice in \cite{Sozzetti2026}. This keeps 922 candidates below 30 M$_{\rm Jup}$ but only 873 candidates below 13 M$_{\rm Jup}$. Finally, we remove candidates with orbital periods $> 5.5$ years (the time span of \emph{Gaia} DR4) because these candidates likely have a strong eccentricity-inclination degeneracy \citep{2016AJ....152...28K, 2021AJ....161..241F, 2026arXiv261200701B}, and therefore asymmetric posteriors for several orbital parameters (including mass). The published DR4 catalog does not account for these asymmetries \citep{sahlmann2026gaiadatarelease4}, which may affect both the mass estimates and \Pexo{} itself. This removes 26 additional candidates and brings our $<13$ M$_{\rm Jup}$ \Pexo = 1 sample down to 847. 

Since the \Pexo = 1 candidates constitute only $\sim 25\%$ of all the candidates with $<13$ M$_{\rm Jup}$, we also use high probability candidates to forecast how the addition of more planets might affect our comparison and conclusions. 
For this analysis, we choose candidates with \Pexo $> 0.5$ and candidates from \cite{Segransan2026} in the \code{gaia_exoplanet_candidates} catalog that are present in the catalog solely because $P_{\rm dark} > 0.5$. This replicates the high probability candidates (\Pexo, $P_{\rm dark} > 0.5$) in Table 3 of \cite{Sozzetti2026}. 
For candidates with lower \Pexo, only \code{m2_lower} and \code{m2_upper} are usually available corresponding to the lower and upper limits on the flux ratio of the companion and the primary such that the primary star is still compatible with being on the main sequence. Although it is not stated explicitly in the paper, \cite{Sozzetti2026} seem to use \code{m2_lower} for candidates included based on the criteria in their work and $M_{\rm dark}$ from \cite{Segransan2026} for candidates included solely because $P_{\rm dark} > 0.5$ for the various mass and probability cuts in Table 3. If we make the same choice, we get 2824 candidates below 30 M$_{\rm Jup}$ and 2299 candidates below 13 M$_{\rm Jup}$ (different due to the 5 fewer $P_{\rm dark}$ candidates overall in the \code{gaia_exoplanet_candidates} table that we noted earlier). However, given the inconsistency between \code{m2_lower} and $M_{\rm dark}$, we instead choose to use \code{m2} when available and either take $M_{\rm dark}$ from \cite{Segransan2026} or calculate it for our companion mass estimates. Such a choice does not affect the number of candidates below 30 M$_{\rm Jup}$ but reduces the number of $<$ 13 M$_{\rm Jup}$ candidates to 1958. This implies that a substantial number of candidates included in the $<$ 13 M$_{\rm Jup}$ catalog by \cite{Sozzetti2026} have masses such that \code{m2_lower} $<$ 13 M$_{\rm Jup}$ but the median \code{m2} or $M_{\rm dark} >$ 13 M$_{\rm Jup}$. Further removing candidates with periods $> 5.5$ years, we obtain 1848 candidates below 13 M$_{\rm Jup}$ for our high probability catalog. 

\begin{figure*}
    \centering
    \includegraphics[width=\linewidth]{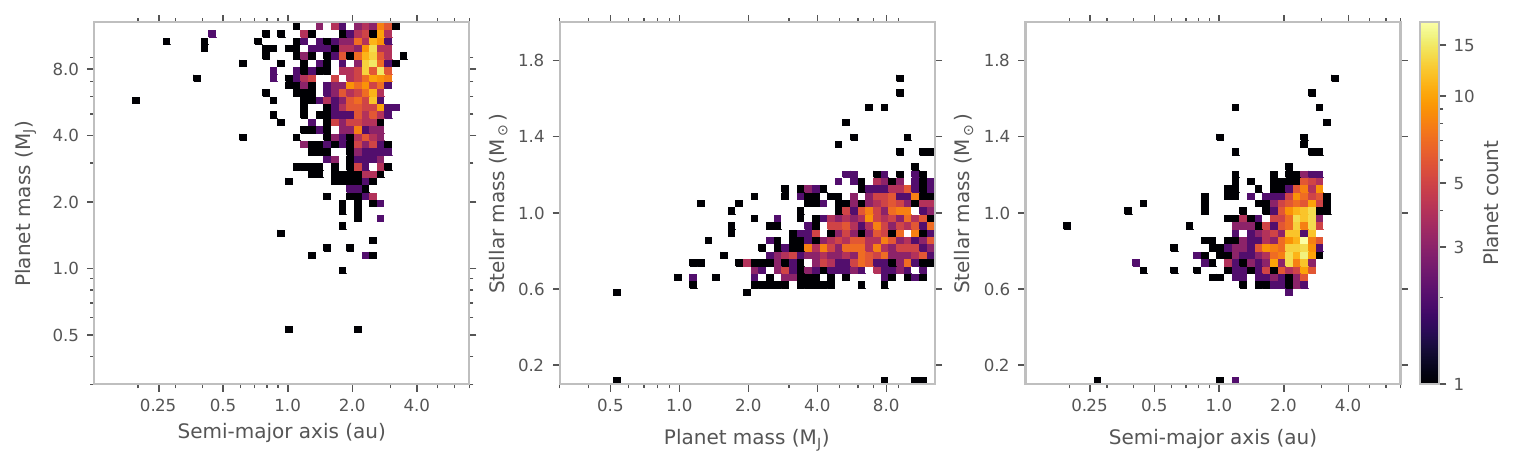}
    \includegraphics[width=\linewidth]{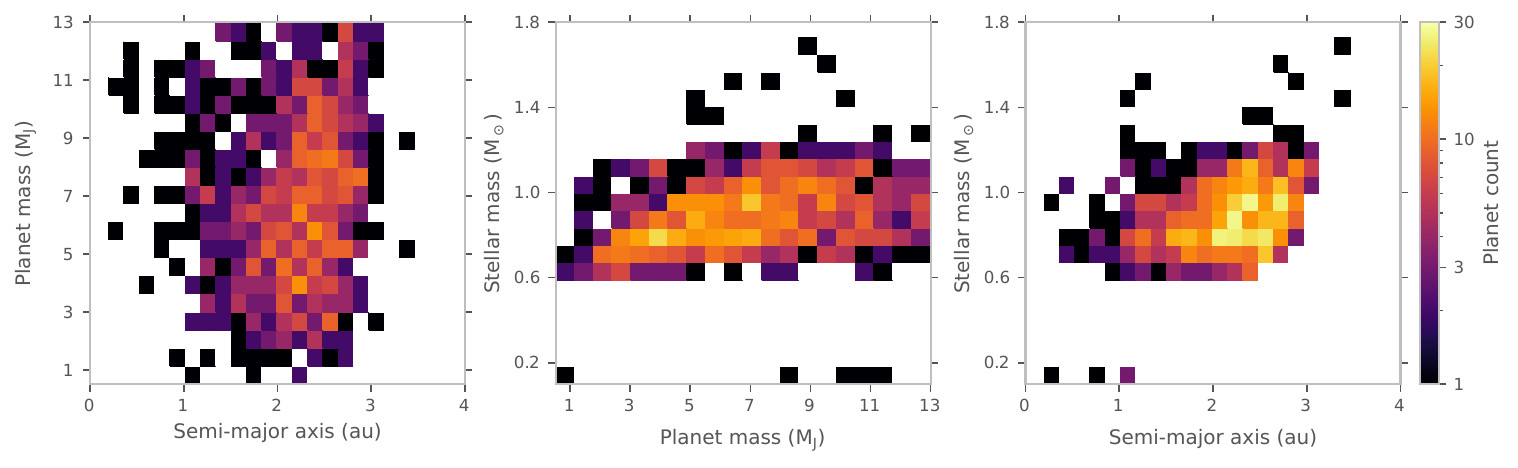}
    \caption{2D histograms of the \emph{Gaia} planet candidates with \Pexo = 1 with bins identical to those in \cite{Lammers2025} and \cite{Chachan2026a} in the top panel (to enable comparison) and larger bins and linear axes in the bottom panel (to elucidate patterns). Planets around M stars ($< 0.6\,{\rm M}_\odot$) and higher mass stars are essentially missing. The dearth of planets around M stars is also reflected in the absence of high mass ($\gtrsim 10$ M$_{\rm Jup}$) planets at $<1$ au that were predicted by \cite{Lammers2025}. The planet mass at which detections peak increases with increasing stellar mass, i.e., higher mass super-Jupiters are less common around lower mass stars even though they would be easier to detect. The planet population's semi-major axis distribution does not appear to be stellar-mass dependent beyond what one might expect from orbital period's dependence on stellar mass and the span of \emph{Gaia} DR4's data (see Figure~\ref{fig:semimajor_period_hist_Mstar_bins}).}
    \label{fig:planets_2D_hist}
\end{figure*}

In the limit of $M_{\rm dark} \ll M_1$, Equation~\ref{eq:Mdark} simplifies to give the following expression for the angular semi-major axis of the photocenter \citep{Lammers2025}:
\begin{equation}
    a_0 \approx 95.4~\mu{\rm as} \left( \frac{M_{\rm dark}}{M_1} \cdot \frac{1~M_\odot}{1~{\rm M_{Jup}}} \right)
    \left( \frac{a}{d} \cdot \frac{10~{\rm pc}}{1~{\rm au}} \right),
    \label{eq:a0_simplified}
\end{equation}
which depends just on the mass ratio $M_{\rm dark} / M_1$ and the angular semi-major axis of the planet $a/d$ (with $a$ being the planet's semi-major axis and $d = 1/\varpi$ being the distance to the host star). This expression will be useful for understanding which features of the \emph{Gaia} giant planet population are driven by survey incompleteness and which by the underlying occurrence rate. Finally, we primarily restrict our analysis to $<13$ M$_{\rm Jup}$ objects. This choice is driven not by a dogmatic insistence on using this threshold as the boundary between planets and brown dwarfs but by expediency. A comparison of the observed population with predictions in \cite{Chachan2026a} and \cite{Lammers2025} requires such a mass cut to match the analyses in these studies. This choice has a limited effect on our conclusions because of the relatively few objects with \Pexo = 1 between $13$--$30$ M$_{\rm Jup}$. 

\begin{figure*}
    \centering
    \includegraphics[width=\linewidth]{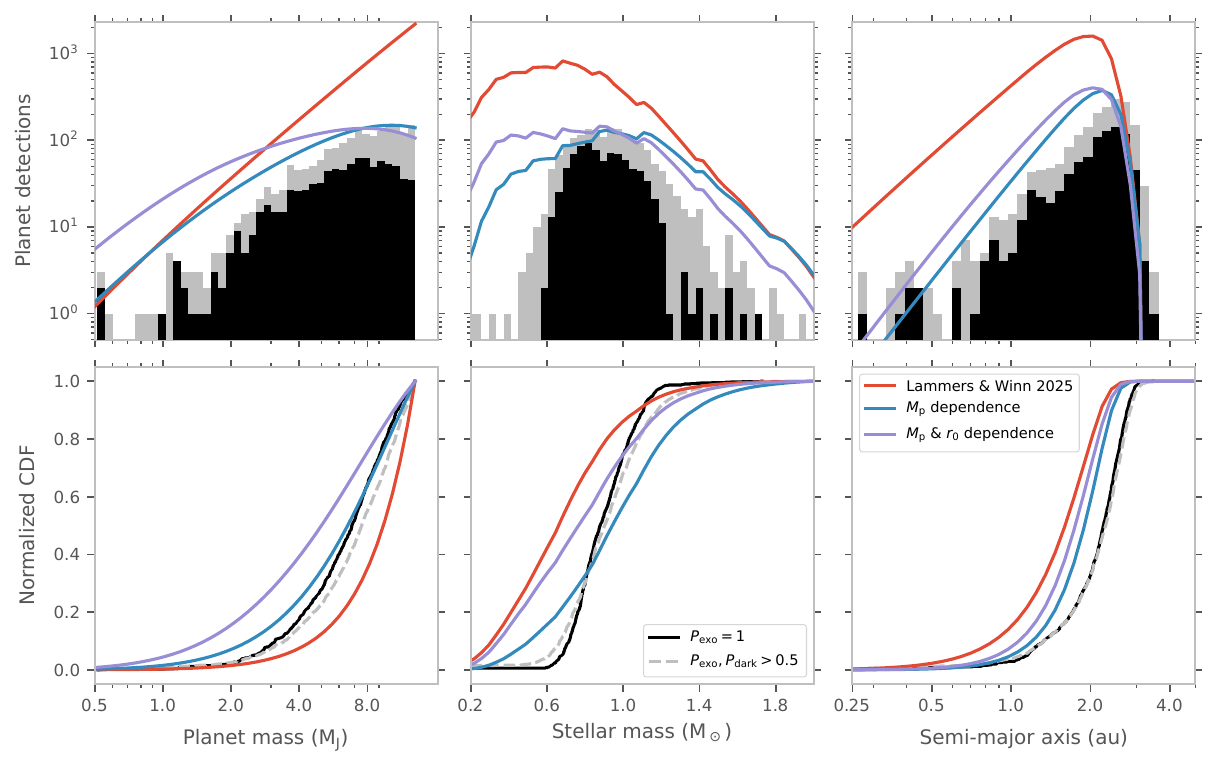}
    \caption{Black: \Pexo = 1 population, gray: high probability sample, red: \cite{Lammers2025} based on the occurrence rate model of \cite{Fulton2021}, blue and purple: from \cite{Chachan2026a} for occurrence rate models that incorporate dependence of $M_{\rm p}$ on $M_\star$, with purple indicating a model in which the location of occurrence rate peak also varies with $M_\star$. Models that incorporate $M_{\rm p}$ dependence on $M_\star$ provide a significantly better match to the observed population. A striking difference between the predictions and the observations is the almost complete absence of giant planets around M dwarfs discovered by \emph{Gaia}.}
    \label{fig:planets_1D_hist}
\end{figure*}

\section{A post \emph{Gaia} DR4 appraisal of the predicted planet yield}
\label{sec:appraisal}

The astrometric planet yield of \emph{Gaia} will have a profound influence on our knowledge of the giant planet population and occurrence rate. Before the laborious and important task of understanding the completeness of the \emph{Gaia} catalog is completed, it is instructive to compare the actual yield with the predicted yield based on our knowledge of the occurrence rate \textit{prior} to the release of \emph{Gaia} candidates. Such an exercise will reveal where and why the wider community's predictions fell short, with a striking discrepancy between the large planet yield (thousands to tens of thousands, $\sim 14{,}000$ objects $< 13$ M$_{\rm Jup}$ with a semi-analytical calculation and 7,500 objects with injection-recovery tests by \citealt{Lammers2025}) expected by the community and the much lower yield of $\sim 3,600$ objects (with $\sim 2,300$ high probability candidates) below $13$ M$_{\rm Jup}$ \citep{Sozzetti2026, Segransan2026}. Using median masses instead of the 16th percentile estimates brings down the high probability candidates to $< 2{,}000$ (see Section~\ref{sec:Gaia_sample}). 
This lower yield is comparable to the prediction of $\sim 2,500$ objects in \cite{Chachan2026a}, which was made using the semi-analytical formulation of \cite{Lammers2025} that predicted $\sim 14{,}000$ objects from \emph{Gaia} DR4\footnote{Given that \cite{Lammers2025} find 7,500 planets from injection-recovery simulations compared to the 14,000 from semi-analytical calculations for DR4, we can expect the predicted yield of \cite{Chachan2026a} to be lower than 2,500 in the injection-recovery simulations.}. \cite{Chachan2026a} emphasized that occurrence rate should fall off with increasing planet mass (already supported by RV surveys, e.g., \citealt{Fulton2021}) and that the planet mass at which this fall-off happens is stellar-mass dependent. Both these facts are important for explaining the lower yield of \emph{Gaia}. The fall-off in occurrence rate at a mass lower than 10 M$_{\rm Jup}$ lowers the predicted yield from \cite{Lammers2025} by a large fraction. However, if this threshold were not stellar-mass dependent, the predicted yield in \cite{Chachan2026a} would have been higher because it is easier to astrometrically detect a planet of the same mass around a lower mass star. The stellar mass dependence of the threshold giant planet mass at which occurrence rate falls off further keeps the planet yield in check by removing massive super-Jupiters that would be easier to detect around lower mass stars. 

\begin{figure}
    \centering
    \includegraphics[width=\linewidth]{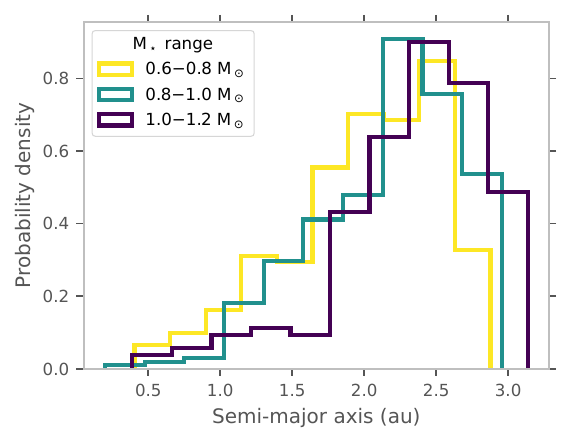}
    \includegraphics[width=\linewidth]{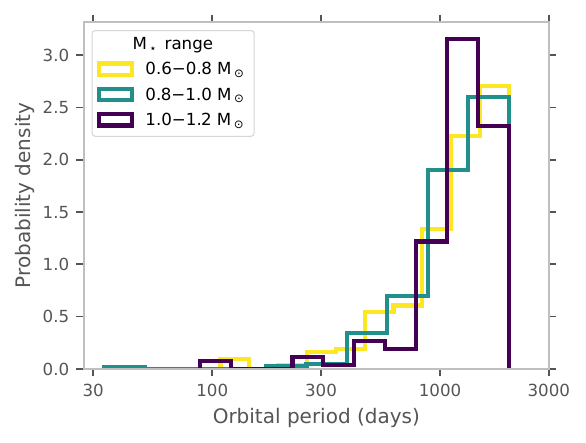}
    \caption{1D histograms of planet semi-major axes and orbital periods in three different host star mass bins. Semi-major axis histograms move slightly to lower values as stellar mass decreases but this is because \emph{Gaia} DR4 is a time-limited survey with a sensitivity to planets that depends on orbital period rather than semi-major axis. The orbital period distribution is compatible across these different host star masses. This suggests that the location at which giant planet occurrence rate peaks is not appreciably dependent on stellar mass.}
    \label{fig:semimajor_period_hist_Mstar_bins}
\end{figure}

Figures~\ref{fig:planets_2D_hist} and \ref{fig:planets_1D_hist} show the number of planets with \Pexo = 1 in 2D and 1D histograms of planet mass, semi-major axis, and stellar mass. The bottom panel of Figure~\ref{fig:planets_1D_hist} shows cumulative distribution functions for the population. High probability candidates (\Pexo $> 0.5$) are shown in Figure~\ref{fig:planets_1D_hist} in light grey. These figures offer a direct comparison to predictions in \cite{Lammers2025} and \cite{Chachan2026a}. Several notable features are evident: i) detected giant planets are essentially absent around M stars ($< 0.6 ~ {\rm M}_\odot$) and stars with mass $> 1.2 ~ {\rm M}_\odot$, ii) giant planets seem most common at $2-3$ au with little evidence to suggest that this location moves closer to host stars as stellar mass decreases (even though it becomes easier to detect planets at closer orbital separations around lower mass stars, see also Figure~\ref{fig:semimajor_period_hist_Mstar_bins} and discussion below), iii) high mass super-Jupiters at $< 1$ au that were expected to be found \citep{Lammers2025} around M stars are missing, iv) a closer look at the bottom middle panel of Figure~\ref{fig:planets_2D_hist} reveals that the planet mass with most detections increases with increasing stellar mass.

1D histograms and CDFs in Figure~\ref{fig:planets_1D_hist} further highlight these features and show how they might change as the catalog of planets expands to include high probability candidates. The fall-off in giant planet occurrence rate with increasing planet mass has a dramatic effect on the planet detections (left panel). The observed planet mass CDF matches the predictions in \cite{Chachan2026a} quite well. Interestingly, the largest difference between the \Pexo = 1 and \Pexo $> 0.5$ populations is at higher planet masses, so these additional candidates will mostly populate the $\gtrsim 4~{\rm M_{Jup}}$ range. For host star masses, although the predictions and observations match well in the $0.6 - 1.2~{\rm M}_\odot$ region, there is a notable absence of planets around stars below and above this mass range. 
This is partly due to the selection criterion for these candidates. Most \Pexo = 1 candidates orbit FGK stars because equal mass binaries occupy a distinct space (relative to the main sequence) in the HR diagram for this stellar mass range and are more easily distinguishable from dark companions with comparable astrometric signals \citep{Segransan2026}. 
The addition of \Pexo $> 0.5$ candidates will bring the predictions into better agreement with the observed population for higher mass stars but not for M stars, which will curiously remain devoid of giant planets detected by astrometry. We offer a possible explanation for this dearth of astrometric giants around M stars in a subsequent section. 
Finally, the semi-major axis distribution of \Pexo = 1 candidates matches the \cite{Chachan2026a} predictions quite well but the detected population and CDF are shifted to higher orbital distances due to the 4 year cut-off placed by \cite{Lammers2025} on the orbital period of detectable planets rather than the 5.5 year duration of DR4\footnote{This decision was well motivated by the difficulty of distinguishing between stellar proper motion and orbital motion when the observation baseline is comparable to orbital period but it places a more conservative restriction on detected candidates relative to that adopted by the \emph{Gaia} collaboration.}. In addition, although the semi-major axes of detected planets shift slightly to lower values as stellar mass decreases (Figure~\ref{fig:planets_1D_hist} and top panel of Figure~\ref{fig:semimajor_period_hist_Mstar_bins}), this effect can be entirely explained by \emph{Gaia} DR4 being a time-limited survey whose sensitivity depends on orbital periods rather than semi-major axes of planets. The bottom panel of Figure~\ref{fig:semimajor_period_hist_Mstar_bins} shows that the orbital period distributions around host stars of different masses are indistinguishable. This in turn suggests that the location at which giant planet occurrence rate peaks does not depend perceptibly on stellar mass.

Overall, there is good agreement between the predictions of \cite{Chachan2026a} and the observed population, especially in parts of the parameter space (higher planet masses, host star masses of $0.6-1.2~{\rm M}_\odot$) that are least likely to be affected by low signal-to-noise or the use of \Pexo{} as the selection criterion. The observed population and its comparison with theoretical predictions for the occurrence rate of giant planets offer strong support for a fall-off in the occurrence rate beyond a threshold planet mass and that this threshold is stellar-mass dependent. We next quantify these features of the giant planet occurrence rate by studying the planet population from the \emph{Gaia} catalog and highlight important differences between our predictions from \cite{Chachan2026a} and the observed population.

\section{Planet mass dependence on stellar mass}
\label{sec:Mp_Mstar}

\begin{figure}
    \centering
    \includegraphics[width=\linewidth]{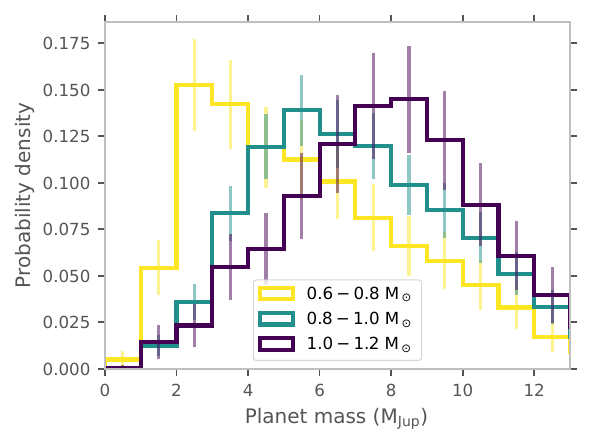}
    \caption{1D histograms of planet mass in three different host star mass bins. 
    These plots explicitly reveal how planet occurrence rate falls off at a certain planet mass that depends on the host star mass. Since it is always easier to detect more massive planets, the fall-off is not due to selection effects. The fall-off at the low mass end of the 2D and 1D histograms is due to detectability.}
    \label{fig:Mp_hist_Mstar_bins}
\end{figure}

Here, we show how the planet mass distribution depends on host star mass. For \Pexo = 1 candidates, we use the provided masses (\code{m1} and \code{m2}) and their uncertainties for the host stars and planets to generate 1000 random samples for each system assuming the posteriors of these quantities are normally distributed. We examine the \code{correlations} column obtained from \code{nss_masses} to account for correlations between \code{m1} and \code{m2} but at least for the \Pexo = 1 candidates, no values were provided in the table and therefore the randomly generated samples are uncorrelated. For each realization of the population, we create a histogram of the planet population's mass for three equally sized stellar mass bins in the $0.6 - 1.2~{\rm M}_\odot$ range. We leave out lower and higher mass stars because of the lack of \Pexo = 1 candidates around them. The average of these 1000 histograms is shown in Figure~\ref{fig:Mp_hist_Mstar_bins}. The planet mass distribution peaks between 1 and 10 M$_{\rm Jup}$ for this stellar mass range but importantly the peak moves to higher planet masses with increasing stellar mass. The fall-off at the lower mass end is a result of declining detectability as planet mass decreases. A simple estimate of the \emph{Gaia}'s survey completeness in \cite{Segransan2026} shows that the mass distribution is consistent with being flat in log-$M_{\rm p}$ space below the mass at which the distribution peaks once completeness has been accounted for. This is compatible with RV results as well, which show that completeness corrected occurrence rate is flat in log-$M_{\rm p}$ space until it falls off in the $3-10~{\rm M_{\rm Jup}}$ range \citep{Fulton2021}. However, the fall-off at higher masses beyond the mass distribution peak has to reflect a real decline in giant planet occurrence. More massive planets are easier to detect (Equation~\ref{eq:a0_simplified}) and if the occurrence rate did not decline with planet mass, the detected planets would be dominated by the highest mass planets in the mass range considered here and the distribution would peak at the right edge of the plot (as evident in the top left panel of Figure~\ref{fig:planets_1D_hist} for planet mass independent occurrence rate from \citealt{Lammers2025}).

\begin{figure}
    \centering
    \includegraphics[width=\linewidth]{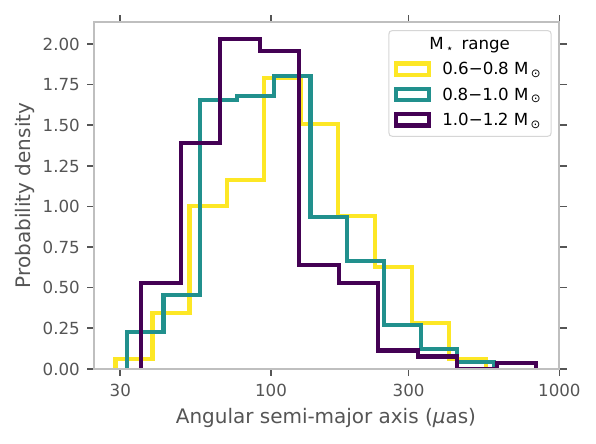}
    \includegraphics[width=\linewidth]{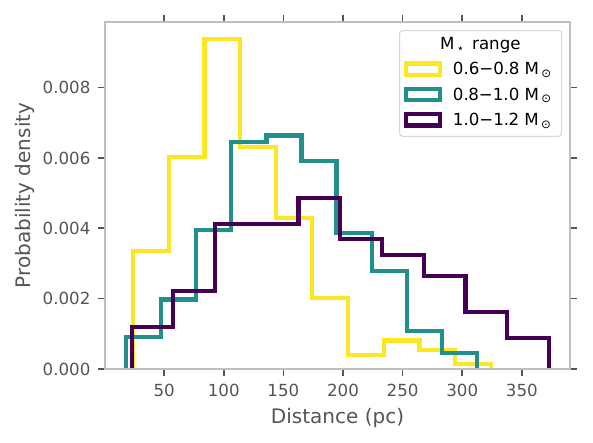}
    \caption{The angular semi-major axis of the photocenter and distance to sources in the \Pexo = 1 catalog, binned by host star mass. The top panel shows that the photocenter angular semi-major axes for planet candidates around different host stars are similar. The left edge of these histograms (which corresponds to lower bounds on planet mass) is set by detectability but the right edge is set by planet occurrence rate. Similar photocenter angular semi-major axes imply similar \textit{mass ratios} with respect to the host star modulo distance to the star (assuming similar planet semi-major axis, see Figure~\ref{fig:semimajor_period_hist_Mstar_bins}). The bottom panel shows the distance distribution. Lower mass host stars are systematically nearer, as expected. The similarity of the photocenter angular semi-major axis and variation of distance as a function of stellar mass translate to a stronger-than-linear dependence of planet mass on $M_\star$.}    \label{fig:astr_semimajor_distance_hist}
\end{figure}

We show histograms of the angular semi-major axis of the photocenter and distance from the Sun (median values reported in the \emph{Gaia} catalog) in Figure~\ref{fig:astr_semimajor_distance_hist} to support the physical validity of the stellar mass dependence of the planet mass at which the giant planet occurrence rate falls off. The photocenter angular semi-major axis distribution is quite similar across the entire stellar mass range considered here. The smaller number of planet detections for separations of $\lesssim 50~\mu$as is consistent with the precision expected from \emph{Gaia} astrometry for stars with \emph{G} magnitude $< 14$ \citep{Holl2023}, which applies to the vast majority of \Pexo = 1 candidates. However, there is no reason to expect the photocenter angular semi-major axis distribution to fall off beyond $100-200~\mu$as unless the objects that could produce such an astrometric signal (within DR4's duration of 5.5 years) are missing. The similarity of the photocenter angular semi-major axis distribution across stellar mass has an important implication --- since completeness correction really ought to be applied to the measured angular semi-major axis of the photocenter based on the precision of \emph{Gaia} (roughly constant for \emph{G} magnitude $< 14$ as stated above), it should have a similar effect on the mass distribution in each of the stellar mass bins we consider. That is, if completeness correction does affect the mass at which the fall-off happens, it is unlikely to affect the $M_\star$ dependence of this mass. 
The similarity of the photocenter angular semi-major axis distribution also hints at similar \textit{mass ratios} of the objects orbiting these stars (so $M_{\rm p} \propto M_\star$) \textit{modulo} the heliocentric distance distribution of these targets (Equation~\ref{eq:a0_simplified}, assuming that planet semi-major axis is not strongly stellar-mass dependent, as we showed above). 
The bottom panel shows the distribution of these host stars' distance (1/parallax) from the Sun. There is a clear stellar-mass dependent effect on the distance distribution due to the luminosity and initial mass function of the host stars, with lower mass stars being more numerous but less luminous and therefore detections being concentrated closer to the Sun. The fact that giant planets around stars of different masses have similar photocenter angular semi-major axes despite more massive host stars being more distant from the Sun suggests that planet mass depends super-linearly on stellar mass.

\begin{figure}
    \centering
    \includegraphics[width=\linewidth]{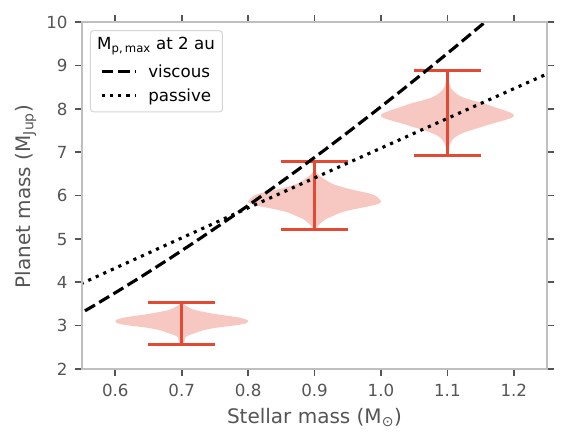}
    \caption{The planet mass at which the observed mass distribution peaks as a function of stellar mass. This mass is calculated by fitting a skewed normal to the planet population in a given $M_\star$ bin. For comparison, we show the maximum mass $M_{\rm p, max}$ set by runaway accretion beyond which giant planet occurrence rate should fall for viscously and passively heated regions at 2 au \citep{Chachan2026a}. The agreement between the prediction and the observations, especially without any attempt to fit the models to the observations, is notable. However, observations differ from the predictions at the lower mass end and suggest a steeper relationship between the planet mass at which the observed mass distribution peaks and host star mass.}
    \label{fig:Mpmax_vs_Mstar}
\end{figure}

To quantify the planet mass at which occurrence rate falls off and its stellar mass dependence, we fit each of the 1000 random samples with a skewed normal from \code{scipy.stats} in \code{Python} for each stellar mass bin and find the planet mass at which the fitted distribution peaks. Our choice of using a skewed normal is motivated by the shape of the mass distributions in Figure~\ref{fig:Mp_hist_Mstar_bins}, which shows that detectability and the fall-off in occurrence rate produce distributions with different skewness in different stellar mass bins. Another advantage of fitting skewed normals is that it fits the measured masses of the planets and does not rely on the choice of planet mass bins. A violin plot of the mass at which the observed planet mass distribution peaks as a function of host star mass is shown in Figure~\ref{fig:Mpmax_vs_Mstar}. There is a clear and strong dependence of this planet mass on the host star mass. We also show predictions from \cite{Chachan2026a} for the maximum planet mass expected from runaway gas accretion in viscously and passively heated regions (at 2 au). Given that we make no attempt to fit the models from \cite{Chachan2026a} to the observations, the extent of the agreement between the predictions and the observations is remarkable. 

However, the differences between the predictions and the observations are notable and instructive. In particular, it appears that the peak planet mass depends more steeply on stellar mass than predicted with a $M_{\rm p, max} \propto M_\star^2$ relation fitting the observations better than the $M_{\rm p, max} \propto M_\star^{3/2}$ dependence in viscously heated regions of the disk. This could hint at additional physics that sets giant planet masses that was not included in \cite{Chachan2026a}. However, a more detailed analysis of the \emph{Gaia} exoplanet candidates and the survey's completeness is warranted before new theoretical explanations are invoked.

\section{Implications, Caveats, and Conclusions}
\label{sec:conclusions}

The giant planet yield of \emph{Gaia} DR4 gives us hints of the underlying occurrence rate of these planets. 
Notably, the number of \emph{Gaia} objects $< 13$ M$_{\rm Jup}$ is significantly smaller than anticipated by the community \citep{Perryman2014, Lammers2025} because giant planet occurrence rate is not log-uniform in mass up to 13 M$_{\rm Jup}$ (or the higher 15 M$_{\rm Jup}$ mass threshold adopted by \citealt{Perryman2014}). Instead, occurrence rate likely drops off in the $3-10$ M$_{\rm Jup}$ range. This was hinted at by previous RV surveys \citep{Fulton2021} and is now strongly supported by \emph{Gaia} DR4 \citep[][this work]{Segransan2026}. However, not only does occurrence rate fall off, the mass at which it falls off is highly likely to be stellar-mass dependent. Massive super-Jupiters ($\sim 5-10$ M$_{\rm Jup}$) would be easier to detect around lower mass stars because they produce a larger astrometric signal (Equation~\ref{eq:a0_simplified}) and yet they are less common than $2-3$ M$_{\rm Jup}$ planets around $0.6-0.8$ M$_\odot$ stars, as we show in this work. In \cite{Chachan2026a}, we calculated theoretical estimates of the planet mass at which occurrence rate would fall and its stellar mass dependence based on expectations from runaway gas accretion. As we show here, our predictions quantitatively captured the mass at which the fall-off happens, its stellar mass dependence, and the effect of these physical features on the \emph{Gaia} DR4 planet yield to a good approximation. This in turn supports the hypothesis that gap opening in viscous disks and their dispersal over a few Myr set final giant planet masses.

In addition, the semi-major axis and period distributions of giant planets indicate that the location at which occurrence rate peaks does not depend appreciably on host star mass. Given that the location of the water snowline varies significantly with stellar mass \citep[e.g.,][]{Ida2016, Chachan2026a}, this suggests that giant planet formation is not highly favored just beyond the water snowline, as suggested by prior theoretical work \citep{Stevenson1988, Venturini2015, Drazkowska2017, Chachan2021} and hinted at by pre-\emph{Gaia} DR4 observations \citep{Meyer2025}. Being beyond the snowline may nonetheless favour giant planet formation but it is not the definitive factor.

Some differences between our predictions and the data are noteworthy, especially the salient absence of giant planets around stars $<0.6$ and $> 1.2~{\rm M}_\odot$. We show in Figure~\ref{fig:planets_1D_hist} that the expansion of the planet sample to include high probability candidates (\Pexo $, P_{\rm dark} > 0.5$) partly fills this void of planets, especially around more massive stars. Nonetheless, the dearth of planets around lower and higher mass stars is intriguing. It is important to highlight that selecting the sample based on \Pexo{} or $P_{\rm dark}$, which rely on our ability to distinguish equal mass binaries from exoplanet candidates via the HR diagram, is particularly problematic for M stars and to a lesser extent for massive stars. A severe lack of planets around M stars might then simply be a result of the selection criteria. If astrometric giant planets continue to be rare around M stars even after careful consideration of the selection criteria, our work presents a possible physical reason for this result: fall-off in occurrence rate of giant planets around M stars at a planet mass lower than what \emph{Gaia} DR4 is sensitive to. In general, we expect this to happen if $M_{\rm p, max}$ is super-linearly dependent on $M_\star$ because at a given heliocentric distance and semi-major axis, the astrometric signal depends only on the mass ratio of the planet and the host star (Equation~\ref{eq:a0_simplified}). In such a scenario, \emph{Gaia} would only detect the tail end of the giant planet distribution around M stars. Our initial analysis supports a strong dependence of $M_{\rm p, max}$ on $M_\star$ that could account for this observation. 

There are several caveats to our analysis that are important to address in future work. First, \Pexo{} is a relatively untested metric for selecting exoplanet candidates and it has known limitations that we have discussed above. Considerations of other criteria that alleviate the shortcomings of \Pexo{} would be valuable for evaluating the planet yield of \emph{Gaia} DR4. Second, the masses of the planets are not true posteriors, but are computed by error propagation from the MAP solution. Multi-modal and asymmetric posteriors are not captured by this framework, and low SNR and/or long-period orbits may have inaccurate or biased estimates. Accurate determination of planet masses and their uncertainties is important not only for studying planet properties but for deciding whether a signal is planetary in origin or not (since it affects \Pexo). Third, the selection function used is an approximation, and we need to perform a proper star-by-star orbit analysis to be sure of the statistics of the planet population.
 
\begin{acknowledgments}
This work has made use of data from the European Space Agency (ESA) mission
{\it Gaia} (\url{https://www.cosmos.esa.int/gaia}), processed by the {\it Gaia}
Data Processing and Analysis Consortium (DPAC,
\url{https://www.cosmos.esa.int/web/gaia/dpac/consortium}). Funding for the DPAC
has been provided by national institutions, in particular the institutions
participating in the {\it Gaia} Multilateral Agreement.  JJF acknowledges the support of an Investigator Grant from the Simons Foundation. SB gratefully acknowledges support from a Simons Foundation Scientific Software Research Faculty Award.
\end{acknowledgments}

%
\facilities{\emph{Gaia}}




\bibliography{sample701}{}

@misc{sahlmann2026gaiadatarelease4,
      title={Gaia Data Release 4: Astrometric orbit determination for exoplanet discovery}, 
      author={J. Sahlmann and J. -B. Delisle and B. Holl and D. Ségransan and A. Sozzetti and M. Pinamonti and D. Barbato and A. Barbieri and C. Cantero and M. Chritin and P. Giacobbe and M. G. Lattanzi and E. Licata and F. Arenou and A. Barbier and P. Gavras and G. Gracia-Abril and N. Leclerc and D. Mohamed and A. Polidoro and J. Portell and W. Roux and G. Sadowski and D. Teyssier},
      year={2026},
      eprint={2612.02820},
      archivePrefix={arXiv},
      primaryClass={astro-ph.EP},
      url={https://arxiv.org/abs/2612.02820}, 
}

@ARTICLE{2016AJ....152...28K,
       author = {{Konopacky}, Q.~M. and {Marois}, C. and {Macintosh}, B.~A. and {Galicher}, R. and {Barman}, T.~S. and {Metchev}, S.~A. and {Zuckerman}, B.},
        title = "{Astrometric Monitoring of the HR 8799 Planets: Orbit Constraints from Self-consistent Measurements}",
      journal = {\aj},
         year = 2016,
        month = aug,
       volume = {152},
       number = {2},
          eid = {28},
        pages = {28},
          doi = {10.3847/0004-6256/152/2/28},
archivePrefix = {arXiv},
       eprint = {1604.08157},
 primaryClass = {astro-ph.EP},
       adsurl = {https://scixplorer.org/abs/2016AJ....152...28K}
}

@ARTICLE{2026arXiv261200701B,
       author = {{Blunt}, Sarah},
        title = "{Orbit-fitting for Directly-imaged Companions}",
      journal = {arXiv e-prints},
         year = 2026,
        month = dec,
          eid = {arXiv:2612.00701},
        pages = {arXiv:2612.00701},
          doi = {10.48550/arXiv.2612.00701},
archivePrefix = {arXiv},
       eprint = {2612.00701},
 primaryClass = {astro-ph.EP},
       adsurl = {https://scixplorer.org/abs/2026arXiv261200701B}
}

@ARTICLE{2021AJ....161..241F,
       author = {{Ferrer-Ch{\'a}vez}, Rodrigo and {Wang}, Jason J. and {Blunt}, Sarah},
        title = "{Biases in Orbital Fitting of Directly Imaged Exoplanets with Small Orbital Coverage}",
      journal = {\aj},
         year = 2021,
        month = may,
       volume = {161},
       number = {5},
          eid = {241},
        pages = {241},
          doi = {10.3847/1538-3881/abf0a8},
archivePrefix = {arXiv},
       eprint = {2103.12877},
 primaryClass = {astro-ph.EP},
       adsurl = {https://scixplorer.org/abs/2021AJ....161..241F}
}

@article{Lammers2025,
  author = {Lammers, Caleb and Winn, Joshua N.},
  title = {On the Exoplanet Yield of Gaia Astrometry},
  journal = {The Astronomical Journal},
  year = {2025},
  volume = {171},
  issn = {1538-3881},
  url = {http://dx.doi.org/10.3847/1538-3881/ae21de},
  doi = {10.3847/1538-3881/ae21de},
  number = {1},
  publisher = {American Astronomical Society},
  month = Dec,
  pages = {18},
}

@misc{Chachan2026a,
  title = {Mapping Giant Planet Occurrence with Stellar Mass and Orbital Separation: Implications for Gaia},
  author = {Yayaati Chachan and Jonathan J. Fortney},
  year = {2026},
  eprint = {2611.40732},
  archiveprefix = {arXiv},
  primaryclass = {astro-ph.EP},
  url = {https://arxiv.org/abs/2611.40732},
}

@ARTICLE{Arenou2026,
       author = {{Arenou}, F. and {Panuzzo}, P. and {Leclerc}, N. and {Halbwachs}, J.-L. and {Faes}, S. and {Roux}, W. and {Bastian}, U. and {Gavras}, P. and {Steidelm{\"u}ller}, H. and {Klioner}, S. and et al.},
        title = "{Gaia DR4: Astrometric Binary Processing}",
      journal = {arXiv e-prints},
         year = 2026,
        month = dec,
          eid = {arXiv:2612.04623},
        pages = {arXiv:2612.04623},
          doi = {10.48550/arXiv.2612.04623},
archivePrefix = {arXiv},
       eprint = {2612.04623},
 primaryClass = {astro-ph.SR},
       adsurl = {https://scixplorer.org/abs/2026arXiv261204623A}
}

@article{Sozzetti2026,
  author = {{Gaia Collaboration} and {Sozzetti}, A. and {Pinamonti}, M. and {Abbas}, U. and {Babusiaux}, C. and {Binnenfeld}, A. and {Damerdji}, Y. and {Gosset}, E. and {Hodgkin}, S.~T. and {Arenou}, F. and et al.},
  title = {{Gaia Data Release 4: The Exoplanet Candidate Catalogue}},
  journal = {arXiv e-prints},
  year = {2026},
  month = dec,
  eid = {arXiv:2612.15775},
  pages = {arXiv:2612.15775},
  archiveprefix = {arXiv},
  eprint = {2612.15775},
  primaryclass = {astro-ph.EP},
  adsurl = {https://scixplorer.org/abs/2026arXiv261215775G},
}

@article{Segransan2026,
  author = {{Gaia Collaboration} and {S{\'e}gransan}, D. and {Delisle}, J.-B. and {Sahlmann}, J. and {Mazeh}, T. and {Holl}, B. and {Cantero Mitjans}, C. and {Arenou}, F. and {Babusiaux}, C. and {Barbieri}, A. and et al.},
  title = {{Gaia Data Release 4 : Exploring the brown-dwarf desert and the architectures of multiple systems from stellar companions down to giant planets}},
  journal = {arXiv e-prints},
  year = {2026},
  month = dec,
  eid = {arXiv:2612.06171},
  pages = {arXiv:2612.06171},
  doi = {10.48550/arXiv.2612.06171},
  archiveprefix = {arXiv},
  eprint = {2612.06171},
  primaryclass = {astro-ph.EP},
  adsurl = {https://scixplorer.org/abs/2026arXiv261206171G},
}

@article{Fulton2021,
  title = {California {Legacy} {Survey}. {II}. {Occurrence} of {Giant} {Planets} beyond the {Ice} {Line}},
  volume = {255},
  issn = {0067-0049},
  url = {https://ui.adsabs.harvard.edu/abs/2021ApJS..255...14F/abstract},
  doi = {10.3847/1538-4365/abfcc1},
  language = {en},
  number = {1},
  urldate = {2026-06-18},
  journal = {The Astrophysical Journal Supplement Series},
  author = {Fulton, Benjamin J. and Rosenthal, Lee J. and Hirsch, Lea A. and Isaacson, Howard and Howard, Andrew W. and Dedrick, Cayla M. and Sherstyuk, Ilya A. and Blunt, Sarah C. and Petigura, Erik A. and Knutson, Heather A. and Behmard, Aida and Chontos, Ashley and Crepp, Justin R. and Crossfield, Ian J. M. and Dalba, Paul A. and Fischer, Debra A. and Henry, Gregory W. and Kane, Stephen R. and Kosiarek, Molly and Marcy, Geoffrey W. and Rubenzahl, Ryan A. and Weiss, Lauren M. and Wright, Jason T.},
  month = jul,
  year = {2021},
  pages = {14},
}

@article{Holl2023,
  title = {\emph{Gaia} Data Release 3: Astrometric orbit determination with Markov chain Monte Carlo and genetic algorithms: Systems with stellar, sub-stellar, and planetary mass companions},
  volume = {674},
  issn = {1432-0746},
  url = {http://dx.doi.org/10.1051/0004-6361/202244161},
  doi = {10.1051/0004-6361/202244161},
  journal = {Astronomy \& Astrophysics},
  publisher = {EDP Sciences},
  author = {Holl, B. and Sozzetti, A. and Sahlmann, J. and Giacobbe, P. and Ségransan, D. and Unger, N. and Delisle, J.-B. and Barbato, D. and Lattanzi, M. G. and Morbidelli, R. and Sosnowska, D.},
  year = {2023},
  month = Jun,
  pages = {A10},
}

@article{Prusti2016,
  author = {{Gaia Collaboration} and Prusti, T. and de Bruijne, J. H. J. and Brown, A. G. A. and Vallenari, A. and Babusiaux, C. and Bailer-Jones, C. A. L. and Bastian, U. and Biermann, M. and Evans, D. W. and Eyer, L. and Jansen, F. and Jordi, C. and Klioner, S. A. and Lammers, U. and Lindegren, L. and Luri, X. and Mignard, F. and Milligan, D. J. and Panem, C. and Poinsignon, V. and Pourbaix, D. and Randich, S. and Sarri, G. and Sartoretti, P. and Siddiqui, H. I. and Soubiran, C. and Valette, V. and van Leeuwen, F. and Walton, N. A. and Aerts, C. and Arenou, F. and Cropper, M. and Drimmel, R. and Høg, E. and Katz, D. and Lattanzi, M. G. and O’Mullane, W. and Grebel, E. K. and Holland, A. D. and Huc, C. and Passot, X. and Bramante, L. and Cacciari, C. and Castañeda, J. and Chaoul, L. and Cheek, N. and De Angeli, F. and Fabricius, C. and Guerra, R. and Hernández, J. and Jean-Antoine-Piccolo, A. and Masana, E. and Messineo, R. and Mowlavi, N. and Nienartowicz, K. and Ordóñez-Blanco, D. and Panuzzo, P. and Portell, J. and Richards, P. J. and Riello, M. and Seabroke, G. M. and Tanga, P. and Thévenin, F. and Torra, J. and Els, S. G. and Gracia-Abril, G. and Comoretto, G. and Garcia-Reinaldos, M. and Lock, T. and Mercier, E. and Altmann, M. and Andrae, R. and Astraatmadja, T. L. and Bellas-Velidis, I. and Benson, K. and Berthier, J. and Blomme, R. and Busso, G. and Carry, B. and Cellino, A. and Clementini, G. and Cowell, S. and Creevey, O. and Cuypers, J. and Davidson, M. and De Ridder, J. and de Torres, A. and Delchambre, L. and Dell’Oro, A. and Ducourant, C. and Frémat, Y. and García-Torres, M. and Gosset, E. and Halbwachs, J.-L. and Hambly, N. C. and Harrison, D. L. and Hauser, M. and Hestroffer, D. and Hodgkin, S. T. and Huckle, H. E. and Hutton, A. and Jasniewicz, G. and Jordan, S. and Kontizas, M. and Korn, A. J. and Lanzafame, A. C. and Manteiga, M. and Moitinho, A. and Muinonen, K. and Osinde, J. and Pancino, E. and Pauwels, T. and Petit, J.-M. and Recio-Blanco, A. and Robin, A. C. and Sarro, L. M. and Siopis, C. and Smith, M. and Smith, K. W. and Sozzetti, A. and Thuillot, W. and van Reeven, W. and Viala, Y. and Abbas, U. and Abreu Aramburu, A. and Accart, S. and Aguado, J. J. and Allan, P. M. and Allasia, W. and Altavilla, G. and Álvarez, M. A. and Alves, J. and Anderson, R. I. and Andrei, A. H. and Anglada Varela, E. and Antiche, E. and Antoja, T. and Antón, S. and Arcay, B. and Atzei, A. and Ayache, L. and Bach, N. and Baker, S. G. and Balaguer-Núñez, L. and Barache, C. and Barata, C. and Barbier, A. and Barblan, F. and Baroni, M. and Barrado y Navascués, D. and Barros, M. and Barstow, M. A. and Becciani, U. and Bellazzini, M. and Bellei, G. and Bello García, A. and Belokurov, V. and Bendjoya, P. and Berihuete, A. and Bianchi, L. and Bienaymé, O. and Billebaud, F. and Blagorodnova, N. and Blanco-Cuaresma, S. and Boch, T. and Bombrun, A. and Borrachero, R. and Bouquillon, S. and Bourda, G. and Bouy, H. and Bragaglia, A. and Breddels, M. A. and Brouillet, N. and Brüsemeister, T. and Bucciarelli, B. and Budnik, F. and Burgess, P. and Burgon, R. and Burlacu, A. and Busonero, D. and Buzzi, R. and Caffau, E. and Cambras, J. and Campbell, H. and Cancelliere, R. and Cantat-Gaudin, T. and Carlucci, T. and Carrasco, J. M. and Castellani, M. and Charlot, P. and Charnas, J. and Charvet, P. and Chassat, F. and Chiavassa, A. and Clotet, M. and Cocozza, G. and Collins, R. S. and Collins, P. and Costigan, G. and Crifo, F. and Cross, N. J. G. and Crosta, M. and Crowley, C. and Dafonte, C. and Damerdji, Y. and Dapergolas, A. and David, P. and David, M. and De Cat, P. and de Felice, F. and de Laverny, P. and De Luise, F. and De March, R. and de Martino, D. and de Souza, R. and Debosscher, J. and del Pozo, E. and Delbo, M. and Delgado, A. and Delgado, H. E. and di Marco, F. and Di Matteo, P. and Diakite, S. and Distefano, E. and Dolding, C. and Dos Anjos, S. and Drazinos, P. and Durán, J. and Dzigan, Y. and Ecale, E. and Edvardsson, B. and Enke, H. and Erdmann, M. and Escolar, D. and Espina, M. and Evans, N. W. and Eynard Bontemps, G. and Fabre, C. and Fabrizio, M. and Faigler, S. and Falcão, A. J. and Farràs Casas, M. and Faye, F. and Federici, L. and Fedorets, G. and Fernández-Hernández, J. and Fernique, P. and Fienga, A. and Figueras, F. and Filippi, F. and Findeisen, K. and Fonti, A. and Fouesneau, M. and Fraile, E. and Fraser, M. and Fuchs, J. and Furnell, R. and Gai, M. and Galleti, S. and Galluccio, L. and Garabato, D. and García-Sedano, F. and Garé, P. and Garofalo, A. and Garralda, N. and Gavras, P. and Gerssen, J. and Geyer, R. and Gilmore, G. and Girona, S. and Giuffrida, G. and Gomes, M. and González-Marcos, A. and González-Núñez, J. and González-Vidal, J. J. and Granvik, M. and Guerrier, A. and Guillout, P. and Guiraud, J. and Gúrpide, A. and Gutiérrez-Sánchez, R. and Guy, L. P. and Haigron, R. and Hatzidimitriou, D. and Haywood, M. and Heiter, U. and Helmi, A. and Hobbs, D. and Hofmann, W. and Holl, B. and Holland, G. and Hunt, J. A. S. and Hypki, A. and Icardi, V. and Irwin, M. and Jevardat de Fombelle, G. and Jofré, P. and Jonker, P. G. and Jorissen, A. and Julbe, F. and Karampelas, A. and Kochoska, A. and Kohley, R. and Kolenberg, K. and Kontizas, E. and Koposov, S. E. and Kordopatis, G. and Koubsky, P. and Kowalczyk, A. and Krone-Martins, A. and Kudryashova, M. and Kull, I. and Bachchan, R. K. and Lacoste-Seris, F. and Lanza, A. F. and Lavigne, J.-B. and Le Poncin-Lafitte, C. and Lebreton, Y. and Lebzelter, T. and Leccia, S. and Leclerc, N. and Lecoeur-Taibi, I. and Lemaitre, V. and Lenhardt, H. and Leroux, F. and Liao, S. and Licata, E. and Lindstrøm, H. E. P. and Lister, T. A. and Livanou, E. and Lobel, A. and Löffler, W. and López, M. and Lopez-Lozano, A. and Lorenz, D. and Loureiro, T. and MacDonald, I. and Magalhães Fernandes, T. and Managau, S. and Mann, R. G. and Mantelet, G. and Marchal, O. and Marchant, J. M. and Marconi, M. and Marie, J. and Marinoni, S. and Marrese, P. M. and Marschalkó, G. and Marshall, D. J. and Martín-Fleitas, J. M. and Martino, M. and Mary, N. and Matijevič, G. and Mazeh, T. and McMillan, P. J. and Messina, S. and Mestre, A. and Michalik, D. and Millar, N. R. and Miranda, B. M. H. and Molina, D. and Molinaro, R. and Molinaro, M. and Molnár, L. and Moniez, M. and Montegriffo, P. and Monteiro, D. and Mor, R. and Mora, A. and Morbidelli, R. and Morel, T. and Morgenthaler, S. and Morley, T. and Morris, D. and Mulone, A. F. and Muraveva, T. and Musella, I. and Narbonne, J. and Nelemans, G. and Nicastro, L. and Noval, L. and Ordénovic, C. and Ordieres-Meré, J. and Osborne, P. and Pagani, C. and Pagano, I. and Pailler, F. and Palacin, H. and Palaversa, L. and Parsons, P. and Paulsen, T. and Pecoraro, M. and Pedrosa, R. and Pentikäinen, H. and Pereira, J. and Pichon, B. and Piersimoni, A. M. and Pineau, F.-X. and Plachy, E. and Plum, G. and Poujoulet, E. and Prša, A. and Pulone, L. and Ragaini, S. and Rago, S. and Rambaux, N. and Ramos-Lerate, M. and Ranalli, P. and Rauw, G. and Read, A. and Regibo, S. and Renk, F. and Reylé, C. and Ribeiro, R. A. and Rimoldini, L. and Ripepi, V. and Riva, A. and Rixon, G. and Roelens, M. and Romero-Gómez, M. and Rowell, N. and Royer, F. and Rudolph, A. and Ruiz-Dern, L. and Sadowski, G. and Sagristà Sellés, T. and Sahlmann, J. and Salgado, J. and Salguero, E. and Sarasso, M. and Savietto, H. and Schnorhk, A. and Schultheis, M. and Sciacca, E. and Segol, M. and Segovia, J. C. and Segransan, D. and Serpell, E. and Shih, I-C. and Smareglia, R. and Smart, R. L. and Smith, C. and Solano, E. and Solitro, F. and Sordo, R. and Soria Nieto, S. and Souchay, J. and Spagna, A. and Spoto, F. and Stampa, U. and Steele, I. A. and Steidelmüller, H. and Stephenson, C. A. and Stoev, H. and Suess, F. F. and Süveges, M. and Surdej, J. and Szabados, L. and Szegedi-Elek, E. and Tapiador, D. and Taris, F. and Tauran, G. and Taylor, M. B. and Teixeira, R. and Terrett, D. and Tingley, B. and Trager, S. C. and Turon, C. and Ulla, A. and Utrilla, E. and Valentini, G. and van Elteren, A. and Van Hemelryck, E. and van Leeuwen, M. and Varadi, M. and Vecchiato, A. and Veljanoski, J. and Via, T. and Vicente, D. and Vogt, S. and Voss, H. and Votruba, V. and Voutsinas, S. and Walmsley, G. and Weiler, M. and Weingrill, K. and Werner, D. and Wevers, T. and Whitehead, G. and Wyrzykowski, Ł. and Yoldas, A. and Žerjal, M. and Zucker, S. and Zurbach, C. and Zwitter, T. and Alecu, A. and Allen, M. and Allende Prieto, C. and Amorim, A. and Anglada-Escudé, G. and Arsenijevic, V. and Azaz, S. and Balm, P. and Beck, M. and Bernstein, H.-H. and Bigot, L. and Bijaoui, A. and Blasco, C. and Bonfigli, M. and Bono, G. and Boudreault, S. and Bressan, A. and Brown, S. and Brunet, P.-M. and Bunclark, P. and Buonanno, R. and Butkevich, A. G. and Carret, C. and Carrion, C. and Chemin, L. and Chéreau, F. and Corcione, L. and Darmigny, E. and de Boer, K. S. and de Teodoro, P. and de Zeeuw, P. T. and Delle Luche, C. and Domingues, C. D. and Dubath, P. and Fodor, F. and Frézouls, B. and Fries, A. and Fustes, D. and Fyfe, D. and Gallardo, E. and Gallegos, J. and Gardiol, D. and Gebran, M. and Gomboc, A. and Gómez, A. and Grux, E. and Gueguen, A. and Heyrovsky, A. and Hoar, J. and Iannicola, G. and Isasi Parache, Y. and Janotto, A.-M. and Joliet, E. and Jonckheere, A. and Keil, R. and Kim, D.-W. and Klagyivik, P. and Klar, J. and Knude, J. and Kochukhov, O. and Kolka, I. and Kos, J. and Kutka, A. and Lainey, V. and LeBouquin, D. and Liu, C. and Loreggia, D. and Makarov, V. V. and Marseille, M. G. and Martayan, C. and Martinez-Rubi, O. and Massart, B. and Meynadier, F. and Mignot, S. and Munari, U. and Nguyen, A.-T. and Nordlander, T. and Ocvirk, P. and O’Flaherty, K. S. and Olias Sanz, A. and Ortiz, P. and Osorio, J. and Oszkiewicz, D. and Ouzounis, A. and Palmer, M. and Park, P. and Pasquato, E. and Peltzer, C. and Peralta, J. and Péturaud, F. and Pieniluoma, T. and Pigozzi, E. and Poels, J. and Prat, G. and Prod’homme, T. and Raison, F. and Rebordao, J. M. and Risquez, D. and Rocca-Volmerange, B. and Rosen, S. and Ruiz-Fuertes, M. I. and Russo, F. and Sembay, S. and Serraller Vizcaino, I. and Short, A. and Siebert, A. and Silva, H. and Sinachopoulos, D. and Slezak, E. and Soffel, M. and Sosnowska, D. and Straižys, V. and ter Linden, M. and Terrell, D. and Theil, S. and Tiede, C. and Troisi, L. and Tsalmantza, P. and Tur, D. and Vaccari, M. and Vachier, F. and Valles, P. and Van Hamme, W. and Veltz, L. and Virtanen, J. and Wallut, J.-M. and Wichmann, R. and Wilkinson, M. I. and Ziaeepour, H. and Zschocke, S.},
  title = {The Gaia mission},
  journal = {Astronomy \& Astrophysics},
  year = {2016},
  volume = {595},
  issn = {1432-0746},
  url = {http://dx.doi.org/10.1051/0004-6361/201629272},
  doi = {10.1051/0004-6361/201629272},
  publisher = {EDP Sciences},
  month = Nov,
  pages = {A1},
}

@article{Brown2026,
  author = {Gaia Collaboration and Brown, A.G.A. and Vallenari, A. and Sahlmann, J. and de Bruijne, J.H.J. and Prusti, T. and Arenou, F. and Babusiaux, C. and Bakker, J. and Barbier, A. and Biermann, M. and Creevey, O.L. and Ducourant, C. and Evans, D.W. and Eyer, L. and Jordi, C. and Klioner, S.A. and Lammers, U. and Lindegren, L. and Luri, X. and Mignard, F. and Randich, S. and Sartoretti, P. and Smiljanic, R. and Tanga, P. and Teyssier, D. and Walton, N.A. and Aerts, C. and Bailer-Jones, C.A.L. and Bastian, U. and Cropper, M. and Drimmel, R. and Hutton, A. and Jansen, F. and Katz, D. and Lattanzi, M.G. and Nicolas, C. and Soubiran, C. and Thévenin, F. and van Leeuwen, F. and Andrae, R. and Audard, M. and Blomme, R. and Castañeda, J. and De Angeli, F. and Fabricius, C. and Fouesneau, M. and Frémat, Y. and Galluccio, L. and Guerrier, A. and Heiter, U. and Masana, E. and Messineo, R. and Nienartowicz, K. and Pailler, F. and Panuzzo, P. and Roux, W. and Seabroke, G.M. and Sordo, R. and Gracia-Abril, G. and Mora, A. and Portell, J. and Altmann, M. and Benson, K. and Berthier, J. and Burgess, P.W. and Busonero, D. and Busso, G. and Cacciari, C. and Cánovas, H. and Carrasco, J.M. and Carry, B. and Cellino, A. and Cheek, N. and Clementini, G. and Damerdji, Y. and Davidson, M. and de Teodoro, P. and Delchambre, L. and Dell’Oro, A. and Fraile Garcia, E. and Garabato, D. and García-Lario, P. and Garralda Torres, N. and Gavras, P. and Haigron, R. and Hambly, N.C. and Harrison, D.L. and Hatzidimitriou, D. and Hernández, J. and Hestroffer, D. and Hodgkin, S.T. and Holl, B. and Jamal, S. and Jevardat de Fombelle, G. and Jordan, S. and Krone-Martins, A. and Lanzafame, A.C. and Lobel, A. and Löffler, W. and Lorca, A. and Marchal, O. and Marrese, P.M. and Moitinho, A. and Montegriffo, P. and Muinonen, K. and Nuñez Campos, M. and Oreshina-Slezak, I. and Osborne, P. and Pancino, E. and Pauwels, T. and Recio-Blanco, A. and Riello, M. and Robin, A.C. and Roegiers, T. and Sarro, L.M. and Siopis, C. and Smith, M. and Sozzetti, A. and Utrilla, E. and Weingrill, K. and Zhao, H. and Abbas, U. and Άbrahám, P. and Abreu Aramburu, A. and Ahmed, S. and Akhmetov, V.S. and Alessi, B. and Almeida, D. and Altavilla, G. and Άlvarez, M.A. and Anders, F. and Anderson, R.I. and Anglada Varela, E. and Antoja, T. and Baig, S. and Baines, D. and Bakaev, N. and Baker, S.G. and Balaguer-Núñez, L. and Balog, Z. and Barache, C. and Barbieri, A. and Barstow, M.A. and Bartolomé, S. and Bashi, D. and Bassilana, J.-L. and Baudeau, N. and Becciani, U. and Bellas-Velidis, I. and Bellazzini, M. and Beordo, W. and Bernet, M. and Bertolotto, C. and Bertone, S. and Bianchi, L. and Binnenfeld, A. and Bland-Hawthorn, J. and Boch, T. and Boeche, C. and Boix Duran, F. and Bombrun, A. and Bossini, D. and Bouquillon, S. and Bragaglia, A. and Braine, J. and Bramante, L. and Breedt, E. and Brouillet, N. and Bucciarelli, B. and Butkevich, A.G. and Buzzi, R. and Caballero, I. and Cabezas, D. and Caffau, E. and Cancelliere, R. and Cantat-Gaudin, T. and Cantero Mitjans, C. and Capilla Guilarte, D. and Carballo, R. and Carlucci, T. and Carnerero, M.I. and Casamiquela, L. and Casey, A.R. and Cassam-Chenaï, G. and Castellani, M. and Castro-Ginard, A. and Cesare, V. and Chamarthi, S. and Charlot, P. and Chaudet, C. and Chemin, L. and Chiavassa, A. and Chornay, N. and Chosson, D. and Chritin, M. and Cooper, W.J. and Cornez, T. and Couanon, A. and Cowell, S. and Cristi-Cambiaso, N. and Crosta, M. and Crowley, C. and Cruz Reyes, M. and Dafonte, C. and Dal Ponte, M. and David, M. and de Laverny, P. and De March, R. and De Ridder, J. and De Somma, G. and de Souza, R. and de Torres, A. and del Peloso, E.F. and Delbo, M. and Delgado, A. and Delisle, J.-B. and Demleitner, M. and Denglos, L. and Dharmawardena, T.E. and Di Giacomo, F. and Di Matteo, P. and Diener, C. and Distefano, E. and Dolding, C. and Dolgakov, I. and Dsilva, K. and El-Badry, K. and Enke, H. and Escribano, J.J. and Esquej, P. and Fabrizio, M. and Faes, S. and Faherty, J.K. and Faigler, S. and Fatović, M. and Fedorets, G. and Fernandez Centeno, A. and Fernández-Hernández, J. and Fernique, P. and Fienga, A. and Figueras, F. and Filipello, L. and Fouron, C. and Gai, M. and Gaillard, N. and Galinier, M. and Garcia-Serrano, A. and Garofalo, A. and Gerlach, E. and Geyer, R. and Giacobbe, P. and Gilmore, G. and Girona, S. and Giuffrida, G. and Gomboc, A. and Gomez, A. and González-Núñez, J. and Gosset, E. and Granvik, M. and Gregori Barrera, V. and Grieger, B. and Guerra, R. and Gutiérrez-Sánchez, R. and Halbwachs, J.-L. and Harnqvist, S. and Haywood, M. and Helmi, A. and Hidalgo, S.L. and Hilger, T. and Hobbs, D. and Hottier, C. and Huckle, H.E. and Huijse, P. and Hurtado Moreno, J. and Illingworth, M. and Jiménez-Arranz, Ó. and Jorissen, A. and Juaristi Campillo, J. and Juhasz, T. and Kaczmarek, Z. and Kallimanis, I.N. and Kervella, P. and Khanna, S. and Kordopatis, G. and Korn, A.J. and Kόspál, Ά. and Kostrzewa-Rutkowska, Z. and Kruszyńska, K. and Lainey, V. and Lambert, S. and Lanza, A.F. and Laporte, C. F. P. and Latorre, A. and Le Campion, J.-F. and Lebreton, Y. and Lebzelter, T. and Leccia, S. and Leclerc, N. and Lecoeur-Taibi, I. and Lecoutre, G. and Liao, S. and Liberato, L. and Licata, E. and Lister, T.A. and Liu, Z. and Lόpez-Miralles, J. and Loup, C. and Madarász, M. and Mahy, L. and Makan, K. and Manche, H. and Manick, R. and Mann, R.G. and Manteiga, M. and Marcellino, C.P. and Marchant, J.M. and Marconi, M. and Marín Pina, D. and Marinoni, S. and Marshall, D.J. and Martín Lozano, J. and Martin Polo, L. and Martín-Fleitas, J.M. and Marton, G. and Mas, C. and Mascarenhas, D. and Masip, A. and Massalkhi, S. and Mazeh, T. and McMillan, P.J. and Meichsner, J. and Merc, J. and Messina, S. and Mészáros, Sz. and Millar, N.R. and Mints, A. and Mohamed, D. and Mohandasan, A. and Molina, D. and Molinaro, R. and Molnár, L. and Monari, G. and Monguiό, M. and Montero, A. and Monti, L. and Morbidelli, R. and Moreira, S. and Morel, T. and Morris, D. and Mowlavi, N. and Mudimadugula, R. and Muraveva, T. and Murphy, C. and Musella, I. and Nagy, Z. and Nardetto, N. and Navarrete, C. and O’Brien, B. and Ogden, A. and Oliveira, J. and Ordenovic, C. and Orenstein, O. and Ortiz de Landaluce, I. and Pagani, C. and Pagano, I. and Palacios Calatayud, J. and Palaversa, L. and Palicio, P.A. and Pallas-Quintela, L. and Panem, C. and Pawlak, M. and Payne-Wardenaar, S. and Pearson, S. and Penttilä, A. and Pérez-Couto, X. and Perina, S. and Phillips, J. and Pinamonti, M. and Pineau, F.-X. and Plachy, E. and Plum, G. and Poggio, E. and Polidoro, A. and Pourbaix, D. and Price-Whelan, A.M. and Prša, A. and Pulone, L. and Rainer, M. and Raiteri, C.M. and Ramos, P. and Ramos-Lerate, M. and Ratajczak, M. and Re Fiorentin, P. and Reylé, C. and Rimoldini, L. and Rios Diaz, C. and Ripepi, V. and Riva, A. and Rix, H.-W. and Rixon, G. and Robichon, N. and Robin, C. and Romero-Gόmez, M. and Roquette, J. and Rowell, N. and Royer, F. and Ruz Mieres, D. and Rybicki, K.A. and Sadowski, G. and Sáez Núñez, A. and Sagristà Sellés, A. and Sairam, L. and Saiz Santos, J. and Sanchez Gimenez, V. and Sanna, N. and Santana-Ros, T. and Sarasso, M. and Schölch, M. and Schultheis, M. and Sciacca, E. and Ségransan, D. and Semczuk, M. and Serpell, E. and Shahaf, S. and Siebert, A. and Siltala, L. and Slezak, E. and Smart, R.L. and Snaith, O.N. and Solano, E. and Soler-Terricabras, T. and Solitro, F. and Souami, D. and Spoto, F. and Squillante, L.A. and Steele, I.A. and Steidelmüller, H. and Stuhlinger, M. and Szabados, L. and Szilágyi, M. and Taris, F. and Taylor, M.B. and Teixeira, R. and Tepper-Garcia, T. and Thuillot, W. and Tolomei, L. and Tonello, N. and Torra, F. and Torralba Elipe, G. and Trabucchi, M. and Trentin, E. and Tsantaki, M. and Turon, C. and Ulla, A. and Unger, N. and van Leeuwen, M. and Vanel, O. and Vecchiato, A. and Dirk, M. and Vicente, D. and Villar, E. and Voutsinas, S. and Weiler, M. and Wicker, M. and Wyrzykowski, Ł. and Yoldas, A. and Zalma, S. and Zorec, J. and Zucker, S. and Župić, A.},
  title = {Gaia Data Release 4. Content and properties},
  journal = {Astronomy \& Astrophysics},
  year = {2026},
  issn = {1432-0746},
  url = {http://dx.doi.org/10.1051/0004-6361/202663679},
  doi = {10.1051/0004-6361/202663679},
  publisher = {EDP Sciences},
  month = Dec,
}

@article{Perryman2014,
  title = {ASTROMETRIC EXOPLANET DETECTION WITH\emph{GAIA}},
  volume = {797},
  issn = {1538-4357},
  url = {http://dx.doi.org/10.1088/0004-637X/797/1/14},
  doi = {10.1088/0004-637x/797/1/14},
  number = {1},
  journal = {The Astrophysical Journal},
  publisher = {American Astronomical Society},
  author = {Perryman, Michael and Hartman, Joel and Bakos, Gaspar A. and Lindegren, Lennart},
  year = {2014},
  month = Nov,
  pages = {14},
}

@article{Ida2016,
  title = {The radial dependence of pebble accretion rates: {A} source of diversity in planetary systems: {I}. {Analytical} formulation},
  volume = {591},
  issn = {0004-6361, 1432-0746},
  shorttitle = {The radial dependence of pebble accretion rates},
  url = {http://www.aanda.org/10.1051/0004-6361/201628099},
  doi = {10.1051/0004-6361/201628099},
  language = {en},
  urldate = {2026-11-29},
  journal = {Astronomy \& Astrophysics},
  author = {Ida, S. and Guillot, T. and Morbidelli, A.},
  month = jul,
  year = {2016},
  pages = {A72},
}

@misc{Meyer2025,
  title = {Gas {Giant} and {Brown} {Dwarf} {Companions}: {Mass} {Ratio} and {Orbital} {Distributions} {From} {A} stars to {M} dwarfs},
  shorttitle = {Gas {Giant} and {Brown} {Dwarf} {Companions}},
  url = {https://scixplorer.org/abs/2025arXiv250805122M},
  doi = {10.48550/arXiv.2508.05122},
  urldate = {2026-11-21},
  publisher = {arXiv},
  author = {Meyer, Michael R. and Li, Yiting and Calissendorf, Per and Amara, Adam},
  month = aug,
  year = {2025},
  note = {ADS Bibcode: 2025arXiv250805122M},
}

@article{Venturini2015,
  title = {Critical core mass for enriched envelopes: the role of {H}{\textless}{SUB}{\textgreater}2{\textless}/{SUB}{\textgreater}{O} condensation},
  volume = {576},
  issn = {0004-6361},
  shorttitle = {Critical core mass for enriched envelopes},
  url = {https://ui.adsabs.harvard.edu/abs/2015A&A...576A.114V/abstract},
  doi = {10.1051/0004-6361/201424008},
  language = {en},
  urldate = {2025-08-12},
  journal = {Astronomy and Astrophysics},
  author = {Venturini, J. and Alibert, Y. and Benz, W. and Ikoma, M.},
  month = apr,
  year = {2015},
  pages = {A114},
}

@article{Chachan2021,
  title = {Radial {Gradients} in {Dust}-to-gas {Ratio} {Lead} to {Preferred} {Region} for {Giant} {Planet} {Formation}},
  volume = {919},
  issn = {0004-637X, 1538-4357},
  url = {https://iopscience.iop.org/article/10.3847/1538-4357/ac0bb6},
  doi = {10.3847/1538-4357/ac0bb6},
  language = {en},
  number = {1},
  urldate = {2026-03-13},
  journal = {The Astrophysical Journal},
  author = {Chachan, Yayaati and Lee, Eve J. and Knutson, Heather A.},
  month = sep,
  year = {2021},
  pages = {63},
}

@article{Stevenson1988,
  author = {{Stevenson}, David J. and {Lunine}, Jonathan I.},
  title = {{Rapid formation of Jupiter by diffusive redistribution of water vapor in the solar nebula}},
  journal = {\icarus},
  year = {1988},
  month = jul,
  volume = {75},
  number = {1},
  pages = {146-155},
  doi = {10.1016/0019-1035(88)90133-9},
  adsurl = {https://scixplorer.org/abs/1988Icar...75..146S},
}

@article{Drazkowska2017,
  author = {Drazkowska, J. and Alibert, Y.},
  title = {Planetesimal formation starts at the snow line},
  journal = {Astronomy \& Astrophysics},
  year = {2017},
  volume = {608},
  issn = {1432-0746},
  url = {http://dx.doi.org/10.1051/0004-6361/201731491},
  doi = {10.1051/0004-6361/201731491},
  publisher = {EDP Sciences},
  month = Dec,
  pages = {A92},
}

@article{Cumming2008,
  title = {The Keck Planet Search: Detectability and the Minimum Mass and Orbital Period Distribution of Extrasolar Planets},
  volume = {120},
  issn = {1538-3873},
  url = {http://dx.doi.org/10.1086/588487},
  doi = {10.1086/588487},
  number = {867},
  journal = {Publications of the Astronomical Society of the Pacific},
  publisher = {IOP Publishing},
  author = {Cumming, Andrew and Butler, R. Paul and Marcy, Geoffrey W. and Vogt, Steven S. and Wright, Jason T. and Fischer, Debra A.},
  year = {2008},
  month = May,
  pages = {531–554},
}

@misc{Mayor2011,
  doi = {10.48550/ARXIV.1109.2497},
  url = {https://arxiv.org/abs/1109.2497},
  author = {Mayor, M. and Marmier, M. and Lovis, C. and Udry, S. and Ségransan, D. and Pepe, F. and Benz, W. and Bertaux, J. -L. and Bouchy, F. and Dumusque, X. and Curto, G. Lo and Mordasini, C. and Queloz, D. and Santos, N. C.},
  title = {The HARPS search for southern extra-solar planets XXXIV. Occurrence, mass distribution and orbital properties of super-Earths and Neptune-mass planets},
  publisher = {arXiv},
  year = {2011},
  copyright = {arXiv.org perpetual, non-exclusive license},
}

@article{Wittenmyer2019,
  title = {Cool Jupiters greatly outnumber their toasty siblings: occurrence rates from the Anglo-Australian Planet Search},
  volume = {492},
  issn = {1365-2966},
  url = {http://dx.doi.org/10.1093/mnras/stz3436},
  doi = {10.1093/mnras/stz3436},
  number = {1},
  journal = {Monthly Notices of the Royal Astronomical Society},
  publisher = {Oxford University Press (OUP)},
  author = {Wittenmyer, Robert A and Wang, Songhu and Horner, Jonathan and Butler, R P and Tinney, C G and Carter, B D and Wright, D J and Jones, H R A and Bailey, J and O’Toole, S J and Johns, Daniel},
  year = {2019},
  month = Dec,
  pages = {377–383},
}

@article{Gould2010,
  title = {FREQUENCY OF SOLAR-LIKE SYSTEMS AND OF ICE AND GAS GIANTS BEYOND THE SNOW LINE FROM HIGH-MAGNIFICATION MICROLENSING EVENTS IN 2005-2008},
  volume = {720},
  issn = {1538-4357},
  url = {http://dx.doi.org/10.1088/0004-637X/720/2/1073},
  doi = {10.1088/0004-637x/720/2/1073},
  number = {2},
  journal = {The Astrophysical Journal},
  publisher = {American Astronomical Society},
  author = {Gould, A. and Dong, Subo and Gaudi, B. S. and Udalski, A. and Bond, I. A. and Greenhill, J. and Street, R. A. and Dominik, M. and Sumi, T. and Szymański, M. K. and Han, C. and Allen, W. and Bolt, G. and Bos, M. and Christie, G. W. and DePoy, D. L. and Drummond, J. and Eastman, J. D. and Gal-Yam, A. and Higgins, D. and Janczak, J. and Kaspi, S. and Kozłowski, S. and Lee, C.-U. and Mallia, F. and Maury, A. and Maoz, D. and McCormick, J. and Monard, L. A. G. and Moorhouse, D. and Morgan, N. and Natusch, T. and Ofek, E. O. and Park, B.-G. and Pogge, R. W. and Polishook, D. and Santallo, R. and Shporer, A. and Spector, O. and Thornley, G. and Yee, J. C. and Kubiak, M. and Pietrzyński, G. and Soszyński, I. and Szewczyk, O. and Wyrzykowski, Ł. and Ulaczyk, K. and Poleski, R. and Abe, F. and Bennett, D. P. and Botzler, C. S. and Douchin, D. and Freeman, M. and Fukui, A. and Furusawa, K. and Hearnshaw, J. B. and Hosaka, S. and Itow, Y. and Kamiya, K. and Kilmartin, P. M. and Korpela, A. and Lin, W. and Ling, C. H. and Makita, S. and Masuda, K. and Matsubara, Y. and Miyake, N. and Muraki, Y. and Nagaya, M. and Nishimoto, K. and Ohnishi, K. and Okumura, T. and Perrott, Y. C. and Philpott, L. and Rattenbury, N. and Saito, To. and Sako, T. and Sullivan, D. J. and Sweatman, W. L. and Tristram, P. J. and von Seggern, E. and Yock, P. C. M. and Albrow, M. and Batista, V. and Beaulieu, J. P. and Brillant, S. and Caldwell, J. and Calitz, J. J. and Cassan, A. and Cole, A. and Cook, K. and Coutures, C. and Dieters, S. and Dominis Prester, D. and Donatowicz, J. and Fouqué, P. and Hill, K. and Hoffman, M. and Jablonski, F. and Kane, S. R. and Kains, N. and Kubas, D. and Marquette, J.-B. and Martin, R. and Martioli, E. and Meintjes, P. and Menzies, J. and Pedretti, E. and Pollard, K. and Sahu, K. C. and Vinter, C. and Wambsganss, J. and Watson, R. and Williams, A. and Zub, M. and Allan, A. and Bode, M. F. and Bramich, D. M. and Burgdorf, M. J. and Clay, N. and Fraser, S. and Hawkins, E. and Horne, K. and Kerins, E. and Lister, T. A. and Mottram, C. and Saunders, E. S. and Snodgrass, C. and Steele, I. A. and Tsapras, Y. and Jørgensen, U. G. and Anguita, T. and Bozza, V. and Calchi Novati, S. and Harpsøe, K. and Hinse, T. C. and Hundertmark, M. and Kjærgaard, P. and Liebig, C. and Mancini, L. and Masi, G. and Mathiasen, M. and Rahvar, S. and Ricci, D. and Scarpetta, G. and Southworth, J. and Surdej, J. and Thöne, C. C. and },
  year = {2010},
  month = Aug,
  pages = {1073–1089},
}

@article{Suzuki2016,
  title = {THE EXOPLANET MASS-RATIO FUNCTION FROM THE MOA-II SURVEY: DISCOVERY OF A BREAK AND LIKELY PEAK AT A NEPTUNE MASS},
  volume = {833},
  issn = {1538-4357},
  url = {http://dx.doi.org/10.3847/1538-4357/833/2/145},
  doi = {10.3847/1538-4357/833/2/145},
  number = {2},
  journal = {The Astrophysical Journal},
  publisher = {American Astronomical Society},
  author = {Suzuki, D. and Bennett, D. P. and Sumi, T. and Bond, I. A. and Rogers, L. A. and Abe, F. and Asakura, Y. and Bhattacharya, A. and Donachie, M. and Freeman, M. and Fukui, A. and Hirao, Y. and Itow, Y. and Koshimoto, N. and Li, M. C. A. and Ling, C. H. and Masuda, K. and Matsubara, Y. and Muraki, Y. and Nagakane, M. and Onishi, K. and Oyokawa, H. and Rattenbury, N. and Saito, To. and Sharan, A. and Shibai, H. and Sullivan, D. J. and Tristram, P. J. and Yonehara, A. and },
  year = {2016},
  month = Dec,
  pages = {145},
}

@article{Clanton2016,
  title = {SYNTHESIZING EXOPLANET DEMOGRAPHICS: A SINGLE POPULATION OF LONG-PERIOD PLANETARY COMPANIONS TO M DWARFS CONSISTENT WITH MICROLENSING, RADIAL VELOCITY, AND DIRECT IMAGING SURVEYS},
  volume = {819},
  issn = {1538-4357},
  url = {http://dx.doi.org/10.3847/0004-637X/819/2/125},
  doi = {10.3847/0004-637x/819/2/125},
  number = {2},
  journal = {The Astrophysical Journal},
  publisher = {American Astronomical Society},
  author = {Clanton, Christian and Gaudi, B. Scott},
  year = {2016},
  month = Mar,
  pages = {125},
}

@article{Fernandes2019,
  author = {{Fernandes}, Rachel B. and {Mulders}, Gijs D. and {Pascucci}, Ilaria and {Mordasini}, Christoph and {Emsenhuber}, Alexandre},
  title = {{Hints for a Turnover at the Snow Line in the Giant Planet Occurrence Rate}},
  journal = {\apj},
  year = {2019},
  month = mar,
  volume = {874},
  number = {1},
  eid = {81},
  pages = {81},
  doi = {10.3847/1538-4357/ab0300},
  archiveprefix = {arXiv},
  eprint = {1812.05569},
  primaryclass = {astro-ph.SR},
  adsurl = {https://ui.adsabs.harvard.edu/abs/2019ApJ...874...81F},
}

@article{Choksi2023,
  title = {The maximum accretion rate of a protoplanet: how fast can runaway be?},
  volume = {525},
  copyright = {https://academic.oup.com/journals/pages/open\_access/funder\_policies/chorus/standard\_publication\_model},
  issn = {0035-8711, 1365-2966},
  shorttitle = {The maximum accretion rate of a protoplanet},
  url = {https://academic.oup.com/mnras/article/525/2/2806/7232547},
  doi = {10.1093/mnras/stad2269},
  language = {en},
  number = {2},
  urldate = {2026-08-04},
  journal = {Monthly Notices of the Royal Astronomical Society},
  author = {Choksi, Nick and Chiang, Eugene and Fung, Jeffrey and Zhu, Zhaohuan},
  month = aug,
  year = {2023},
  pages = {2806--2819},
}

@article{Tanigawa2016,
  title = {{FINAL} {MASSES} {OF} {GIANT} {PLANETS}. {II}. {JUPITER} {FORMATION} {IN} {A} {GAS}-{DEPLETED} {DISK}},
  volume = {823},
  issn = {0004-637X, 1538-4357},
  url = {https://iopscience.iop.org/article/10.3847/0004-637X/823/1/48},
  doi = {10.3847/0004-637X/823/1/48},
  number = {1},
  urldate = {2026-11-21},
  journal = {The Astrophysical Journal},
  author = {Tanigawa, Takayuki and Tanaka, Hidekazu},
  month = may,
  year = {2016},
  pages = {48},
}

@article{Ginzburg2019,
  title = {The end of runaway: how gap opening limits the final masses of gas giants},
  volume = {487},
  issn = {0035-8711},
  shorttitle = {The end of runaway},
  url = {https://doi.org/10.1093/mnras/stz1322},
  doi = {10.1093/mnras/stz1322},
  number = {1},
  urldate = {2026-11-21},
  journal = {Monthly Notices of the Royal Astronomical Society},
  author = {Ginzburg, Sivan and Chiang, Eugene},
  month = jul,
  year = {2019},
  pages = {681--690},
}

@article{Rosenthal2020,
  title = {How consumption and repulsion set planetary gap depths and the final masses of gas giants},
  volume = {498},
  copyright = {https://academic.oup.com/journals/pages/open\_access/funder\_policies/chorus/standard\_publication\_model},
  issn = {0035-8711, 1365-2966},
  url = {https://academic.oup.com/mnras/article/498/2/2054/5859965},
  doi = {10.1093/mnras/staa1721},
  language = {en},
  number = {2},
  urldate = {2026-11-21},
  journal = {Monthly Notices of the Royal Astronomical Society},
  author = {Rosenthal, M M and Chiang, E I and Ginzburg, S and Murray-Clay, R A},
  month = sep,
  year = {2020},
  pages = {2054--2067},
}

@misc{VanZandt2026,
  title = {The {Giant} {Planet} {Mass} {Function} {Across} {Stellar} {Mass} and {Metallicity}: {Massive} {Stars} {Make} {Massive} {Planets}},
  shorttitle = {The {Giant} {Planet} {Mass} {Function} {Across} {Stellar} {Mass} and {Metallicity}},
  url = {https://scixplorer.org/abs/2026arXiv261103613V},
  doi = {10.48550/arXiv.2611.03613},
  urldate = {2026-11-21},
  publisher = {arXiv},
  author = {Van Zandt, Judah and Bowler, Brendan},
  month = nov,
  year = {2026},
  note = {ADS Bibcode: 2026arXiv261103613V},
}

@electronic{Mamajek2022,
  author = {Mamajek, E. E.},
  title = {A modern mean dwarf stellar color and effective temperature sequence, Online table, version 2022.04.16, updating Pecaut \& Mamajek (2013)},
  year = {2022},
  url = {http://www.pas.rochester.edu/~emamajek/EEM_dwarf_ UBVIJHK_colors_Teff.txt},
}
\bibliographystyle{aasjournalv7}



\end{document}